\documentclass[prb,twocolumn,superscriptaddress,showpacs,amsmath,amssymb,floatfix]{revtex4-2}
\usepackage{graphicx}
\usepackage{bm}
\usepackage{booktabs}
\newcommand{\Zs}{Z^{*}}

\begin{document}

\title{Linear-scaling computation of Wannier functions: Applications to amorphous silicon, amorphous silica and Born effective charges}

\author{David A. Drabold}
\affiliation{Department of Physics and Astronomy, Ohio University, Athens, Ohio 45701, USA}

\date{December 8, 2026}

\begin{abstract}
Wannier functions make the electronic structure of a glass chemically readable, but the usual construction starts from eigenvectors and costs $O(N^3)$.
I present a general diagonalization-free, linear-scaling construction, applied to amorphous silicon and amorphous SiO$_2$ described by a local-orbital basis.
Chebyshev-filtered candidate orbitals span the occupied space: O $2s/2p$ orbitals in SiO$_2$, bond orbitals in a-Si, where gap states are taken exactly from a shift-invert window.
On a 1536-atom SiO$_2$ glass and a 4000~K liquid the method reproduces the exact Wannier functions and the electronic coordination of every atom. It also gives the Wannier functions of the 4096-atom a-Si model on which Stephan, Martin and Drabold first computed their decay.
The cost per atom is constant up to 24\,576 atoms of SiO$_2$, whose 65\,536 Wannier functions take 20~min on 48 cores.
Born charges from the $\Gamma$-point Berry phase, computed for 106 sites, are within 2\% of plane-wave results; the atom-centered position operator, common with local orbitals, gives charges 15--17\% too small because it drops the on-site $s$--$p$ dipoles.
The Wannier-center decomposition places the angle dependence of the O charge in the O's own Wannier functions and shows that the Wannier functions of long Si--O bonds follow the Si less, which puts five-fold Si at the top of the range of Si charges.
In the 1536-atom cell about 14\% of every $\Zs$ comes from a uniform response of distant Wannier functions.
\end{abstract}

\maketitle

\section{Introduction}

Wannier functions (WFs) turn the occupied space of an insulator into a set of localized, chemically readable orbitals~\cite{A1,A3,A16}.
In amorphous materials they have been used to identify bonds and defects in a-Si~\cite{C1,C2}, to follow electronic redistribution in silicate melts~\cite{C4}, and, through the modern theory of polarization~\cite{F1,F2,F3}, to compute dynamical charges and infrared spectra of vitreous silica~\cite{D1,D3}.
The standard route obtains the WFs from the eigenvectors of the Hamiltonian, either through the spread minimization of Marzari and Vanderbilt~\cite{A1} or from selected columns of the density matrix (SCDM)~\cite{A4,A6}.
Either way the eigenvectors are needed, at $O(N^3)$ cost.
This limits WF analysis of glasses to a few hundred atoms, while the structural questions of interest (defect statistics, medium-range order, rare environments) call for tens of thousands.

Linear-scaling electronic structure is mature~\cite{B1,B2,B13,B14}: the density matrix of an insulator decays exponentially, and production codes build it in $O(N)$ for $10^4$--$10^6$ atoms~\cite{B22,B23,B26,B27}.
Wannier functions are another matter.
Stephan and Drabold showed in 1998 that a polynomial approximation of the occupied projector, applied to localized trial functions, yields Wannier-like functions without diagonalization~\cite{B32,B33}.
With Martin they computed these functions in a 4096-atom a-Si model out to seven bond steps.
The decay was exponential, did not depend on the local distortion, and was the same as in crystalline Si~\cite{SMD00}.
Xiang \emph{et al.}\ combined density-matrix purification, projection of atomic orbitals, $O(N)$ orthogonalization and Jacobi localization in an atomic basis~\cite{B34}.
Related filter-then-localize schemes exist in real-space and finite-element codes~\cite{B37}, and domain-decomposed $\Gamma$-point localization is used for exact exchange in large cells~\cite{B44}.
None of these has been tested against the exact answer on a disordered oxide with defects, where the choice of trial functions can fail locally.

Born effective charges of a-SiO$_2$ are a natural application.
Pasquarello and Car (PC) computed them for a 72-atom model and found a dependence of the O charge on the Si--O--Si angle~\cite{D1}.
Two questions arise for large models.
Can $\Zs$ be computed reliably in a local-orbital basis, where $O(N)$ codes work?
And can $\Zs$ be understood in terms of local quantities, so that it can be transferred to structures too large for finite differences?
The first has a known subtlety: in a local-orbital basis the position operator is not diagonal in the atoms, and truncating it to atom centers is incomplete~\cite{F6,F7,F10}.
Its size has not been quantified for first-principles $\Zs$ in a glass.
For the second, the Wannier-center decomposition of $\Zs$ introduced for BaTiO$_3$~\cite{D6} and applied to liquid water~\cite{D4,D5} has, to my knowledge, not been used for a-SiO$_2$.

In this paper I do three things.
(1) I describe and validate a diagonalization-free, linear-scaling WF construction in the SIESTA local-orbital basis~\cite{B15,B16} and apply it to 1536- and 24\,576-atom SiO$_2$ glasses (Secs.~\ref{sec:method}--\ref{sec:scale}) and to a-Si, where gap states are taken from a shift-invert window (Sec.~\ref{sec:asi}).
(2) I compute $\Zs$ for 106 sites of the 1536-atom glass, compare with PC, and quantify the error of the atom-centered operator (Sec.~\ref{sec:born}).
(3) I decompose each $\Zs$ into contributions of individual WFs and explain the angle dependence of O, the effect of bond length and coordination on Si, and a uniform long-range part (Sec.~\ref{sec:decomp}).

\section{Models and electronic structure}
\label{sec:models}

\paragraph*{Structures.}
Both glasses were made by melt-quench molecular dynamics with the SiOx-ACE-24 machine-learned potential~\cite{ACE24} at a density of 2.20~g/cm$^3$, with one protocol: melting at 6000~K for 20~ps, quenching to 300~K at $10^{13}$~K/s, 20~ps at 300~K and relaxation at fixed cell.
The 1536-atom glass (512~Si, 1024~O, cubic cell $L=28.531$~\AA) contains two five-fold Si and two three-fold O (Si--O cutoff 2.3~\AA).
The 24\,576-atom glass (8192~Si, 16\,384~O, $L=71.893$~\AA; 2.200~g/cm$^3$, residual pressure $-0.11$~GPa) has 99.44\% four-fold Si and 99.79\% two-fold O, with 36 five-fold and 10 three-fold Si, 30 three-fold and 4 one-fold O; the Si--O bond length is $1.618\pm0.018$~\AA.
A 4000~K liquid snapshot of the 1536-atom system (SiOx-ACE-24 NVT) serves as a hard test.

\paragraph*{DFT.}
I use SIESTA~\cite{B15,B16} with several basis sets: single-$\zeta$ (SZ; 4 orbitals per atom, energy shift 0.02~Ry) for all production results, and SZP and DZP for the basis tests (Sec.~\ref{sec:disc} and SM). For SiO$_2$ I use the LDA, norm-conserving ONCVPSP pseudopotentials~\cite{ONCV} in PSML form, a 300~Ry real-space mesh, the $\Gamma$ point and a Fermi--Dirac smearing of 0.1~eV.
The 1536-atom glass has a Kohn--Sham gap of 1.00~eV at this level, and the 4000~K liquid snapshot 0.07~eV.
The small gap of the glass comes from its two charge-transfer defect pairs, not from the network.
The ten highest occupied states lie on the O atoms bonded to the two five-fold Si (68--91\% of each state on these shells), and the lowest empty states on the Si bonded to the two three-fold O (52--55\%).
Without the states that lie mostly on these shells the gap is 3.8~eV.
A 300-atom glass made the same way has no five-fold Si or three-fold O, and its gap is 4.80~eV in the same basis. Its highest occupied state lies on an O of a two-membered ring. The same kind of state is the highest occupied one in the 1536-atom glass once the defect states are set aside (1.16~eV below the HOMO).
Extended states (participation above $N/15$ atoms) begin 5.28~eV apart in the 1536-atom glass and 5.55~eV apart in the 300-atom one (Supplementary Material, SM), so the two networks are electronically alike.
For SiO$_2$ the number of occupied states is $(4n_\mathrm{Si}+6n_\mathrm{O})/2=4n_\mathrm{O}$: 4096 for the 1536-atom glass and 65\,536 for the 24\,576-atom glass.

\paragraph*{The 24\,576-atom system.}
Exact diagonalization is not practical at 24\,576 atoms (98\,304 orbitals).
The self-consistent Hamiltonian was obtained with a kernel-polynomial (KPM) density matrix~\cite{B4,B5} coupled to SIESTA, with localization regions of radius 6.5~\AA, 150 Chebyshev moments and an electronic temperature of 0.3~eV.
The chemical potential was calibrated once, at the exact value for a converged Hamiltonian.
The exact chemical potential, HOMO and LUMO of the resulting Hamiltonian were obtained from sparse $LDL^{T}$ inertia counts (PARDISO~\cite{PARDISO04}), without eigenvectors.
The gap is 0.63~eV.
At this electronic temperature the fractional occupation, $\sum_\mathrm{occ}2(1-f)+\sum_\mathrm{emp}2f$, is 20~$e$ out of 131\,072 ($1.5\times10^{-4}$); its largest contributions sit on three-fold Si and non-bridging O.
On the 1536-atom glass, the same KPM scheme reproduces exact forces to 0.015--0.018~eV/\AA\ (rms) and the exact gap to 0.02~eV.
One pitfall is worth reporting.
If the KPM chemical potential is calibrated on the first, unconverged Hamiltonian of an SCF cycle, the KPM cycle can converge to a state with a gap too large by 0.35--1.4~eV.
This is an artifact of the calibration, not a second Kohn--Sham solution. Exact SCF of the 1536-atom glass ends in the same state whether it starts from that state, from atomic densities or from the converged density (free energies within 2~$\mu$eV, gap 1.00~eV).
A first set of 24\,576-atom Hamiltonians at kT$=0.1$~eV ended in a state with a 0.17~eV gap; I use those only as a test of the WF method under a small gap (Sec.~\ref{sec:scale}).
The KPM coupling to SIESTA, which also drives linear-scaling molecular dynamics of these glasses, will be described separately~\cite{KPMMD}.

\section{Method}
\label{sec:method}

The construction has six steps and one optional one, summarized in Table~\ref{tab:steps}.
No eigenvector of $H$ is used.

\begin{table}[t]
\caption{The steps of the construction and their cost. $N$ is the number of atoms, $K$ the number of Chebyshev terms, $n_\mathrm{def}$ the number of flagged candidates. The candidates are O $2s/2p$ orbitals in SiO$_2$ and bond orbitals in a-Si. Steps 0 and 2$'$ use one sparse factorization of $H-\sigma S$ per shift; its fill-in grows faster than $N$ (Sec.~\ref{sec:disc}).}
\label{tab:steps}
\begin{ruledtabular}
\begin{tabular}{lll}
step & operation & cost \\
\hline
0 & chemical potential (inertia count) & sparse $LDL^T$ \\
1 & filtered candidates, region $R$ & $O(NK)$ \\
2 & local test, non-local repair & $O(N+n_\mathrm{def})$ \\
2$'$ & shift-invert gap states (optional) & sparse $LDL^T$ \\
3 & Newton--Schulz orthonormalization & $O(N)$ \\
4 & second-order $\Gamma$ phase operators & $O(N)$ \\
5 & domain-decomposed Boys localization & $O(N)$/pass \\
\end{tabular}
\end{ruledtabular}
\end{table}

\paragraph*{0. Chemical potential.}
Sparse $LDL^{T}$ factorizations of $H-\sigma S$ count the states below $\sigma$ (Sylvester's law of inertia); bisection on these counts gives the HOMO and LUMO, and $\mu$ is placed at midgap.
No eigenvector is computed.

\paragraph*{1. Candidates.}
In the ionic limit the occupied space of SiO$_2$ is spanned by the O $2s/2p$ orbitals.
I tested this on the exact occupied space of the 1536-atom glass.
The 4096 O orbitals projected on it span it with smallest singular value 0.936, and SCDM on the L\"owdin basis places all 4096 pivots on O.
The candidate set is fixed by chemistry; no bonds are guessed.
Each O orbital $\phi$ is filtered, $t=F(H)\phi$, where $F$ is a smoothed step $\tfrac12\mathrm{erfc}[(E-\mu)/\delta]$ expanded in Chebyshev polynomials with a Jackson kernel~\cite{B3,B4,B29}.
The expansion is applied in a region containing the atoms within $R$ of the O atom (nearsightedness~\cite{B14}); the four orbitals of one O share one region.
The width of the step is $\delta=\min(0.15~\mathrm{eV},E_g/7)$, with $E_g$ the gap. A step of width $\delta$ on a spectrum that lies between $E_\mathrm{min}$ and $E_\mathrm{max}$ needs a number of Chebyshev terms $K\propto(E_\mathrm{max}-E_\mathrm{min})/\delta$, so the cost of the filter rises as the gap closes.

\paragraph*{2. Conditioning and the non-local repair.}
The O-orbital rule fails locally at defects.
In the 4000~K liquid the four filtered orbitals of a one-fold O span only three occupied directions: one combination of them lies almost entirely outside the occupied space (smallest singular value 0.002). The occupied state it should have supplied is a dangling bond on a three-fold Si 15.7~\AA\ away.
For each candidate $k$ the local Gram matrix $G$ gives $r_k = 1/(G^{-1})_{kk}$, the squared distance of the normalized column from the span of its neighbors within 6~\AA.
Candidates with $r_k<0.05$ are flagged.
Within each cluster of flagged columns I drop as many as the local Gram matrix has eigenvalues below 0.05, keeping the rest by maximum-residual pivoting.
The replacements come from the filtered orbitals of all miscoordinated Si in the cell, ranked greedily by their residual against their own local span (a pivoted Cholesky step~\cite{E9}, close in spirit to SCDM~\cite{A4}).
This finds charge-transfer partners at any distance; in the liquid it selects the same Si $s$-like state as exact SCDM.
The repair is applied automatically: no defect is marked by hand, and the test runs on every candidate. In both glasses nothing is flagged, so the repair changes nothing there.

\paragraph*{2$'$. Gap states by shift-invert (optional).}
When the gap holds localized states, they can be taken exactly.
Shift-invert Lanczos with the factor of step 0~\cite{ER80,GLS94}, here through ARPACK~\cite{ARPACK}, gives the states in a window $\mu\pm W$; no other eigenvector is needed.
The occupied window states enter as WFs as they are, all window states are projected out of the candidates, and a pivoted Cholesky selection removes the candidates made redundant.
In the 4096-atom a-Si model (Sec.~\ref{sec:asi}) the 50 states within $\pm0.6$~eV take 45~s and 2.6~GB, with residuals of $3\times10^{-14}$.
SiO$_2$ does not need this step.
In the glasses the states at the gap edges are O-centered; in the 1536-atom glass they lie on the O around the five-fold Si. The candidates already span them, and nothing is flagged. In the liquid the repair finds the dangling-bond state without shift-invert.

\paragraph*{3. Orthonormalization.}
The filtered columns $C$ are orthonormalized in the overlap metric $S$ by the Newton--Schulz iteration $C\leftarrow C(3I-Q)/2$, $Q=C^{T}SC$~\cite{B11,B10}, in sparse arithmetic with elements below $\epsilon$ dropped, until $\max|Q-I|<3\times10^{-4}$.
For normalized columns this is the repeated first-order L\"owdin iteration of Stephan and Drabold, with the overlap recomputed at every step~\cite[Appendix]{B32}.
Two steps suffice in all runs reported here.

\paragraph*{4. Phase operator.}
At the $\Gamma$ point the WF centers and spreads follow from $z_a=\langle w|e^{iG_a x_a}|w\rangle$ with $G_a=2\pi/L_a$~\cite{F3,A9}.
In a local-orbital basis I evaluate the matrix elements between orbitals $\mu$ on atom $I$ and $\nu$ on atom $J$ to second order in $G(x-c)$ about the pair midpoint $c$,
\begin{equation}
\langle\mu|e^{iGx}|\nu\rangle \simeq e^{iGc}\big[S_{\mu\nu}+iG\langle\mu|x-c|\nu\rangle-\tfrac12 G^2\langle\mu|(x-c)^2|\nu\rangle\big],
\label{eq:phase}
\end{equation}
from tables of two-center overlap, dipole and second-moment integrals of the SZ orbitals.
The tables reproduce SIESTA's overlap matrix to $3\times10^{-6}$.
For $I=J$ the dipole term contains the on-site $s$--$p$ elements $\langle s|x|p_x\rangle$; I return to them in Sec.~\ref{sec:born}.
The expansion is converged at second order: adding the third moments changes the Born charges of Sec.~\ref{sec:born} by at most 0.003~$e$ in any element.

\paragraph*{5. Localization.}
I maximize the Boys/Silvestrelli functional $\sum_n\sum_a|z_{a,n}|^2$~\cite{E1,A9,A10} by Jacobi rotations.
The cell is cut into boxes of side $\geq7$~\AA.
For each box, the WFs with centers in the box or in a 3~\AA\ halo around it are optimized by dense all-pairs Jacobi rotations (largest gain first), and the resulting unitary is applied to those columns.
Boxes are grouped into eight parity classes that share no WFs, so the boxes of a class run in parallel.
Successive passes shift the box grid by half a box, so every pair closer than the halo meets in some box.
A pass that raises the functional by less than $10^{-7}$ (relative) ends the localization.

\paragraph*{Analysis.}
Each WF is assigned to the atom of largest Mulliken weight.
The Mulliken bond index $b_\mathrm{OSi}$, the Si population on the WFs of an O, defines an electronic bond if $b_\mathrm{OSi}\geq0.15$; I compare the resulting electronic coordination with the geometric one.

\section{Validation against exact Wannier functions}
\label{sec:valid}

The reference for the 1536-atom glass is built from the exact eigenvectors: SCDM followed by $\Gamma$-point Boys localization with the same phase operator.
At the $\Gamma$ point the Marzari--Vanderbilt spread functional~\cite{A1} reduces to this functional~\cite{A9,A10}, so the reference WFs are the maximally localized (Marzari--Vanderbilt) WFs of the exact occupied space, and the comparison below is a comparison with them.
All 4096 reference WFs sit on O, four per O; the electronic bond count (2050) equals the geometric one, including the two five-fold Si and the two three-fold O.

With $R=10$~\AA, $\epsilon=10^{-4}$ and $\delta=0.15$~eV, the $O(N)$ WFs span the exact occupied space with smallest principal cosine 0.998 (mean $1-3\times10^{-6}$).
The band energy $\mathrm{Tr}(PH)$ is in error by 0.55~meV/atom, and the electronic coordination of every Si and O agrees with the reference.
The mean spread (0.811~\AA) agrees to 0.003~\AA.
Individual centers differ from the reference by 0.03~\AA\ on average.
These differences are rotations among the four WFs of one O, where the Boys optimum is nearly degenerate.
The sum of the four centers of each O, which is what enters dipoles and $\Zs$, agrees to 0.002~\AA.

\begin{figure*}[t]
\includegraphics[width=\textwidth]{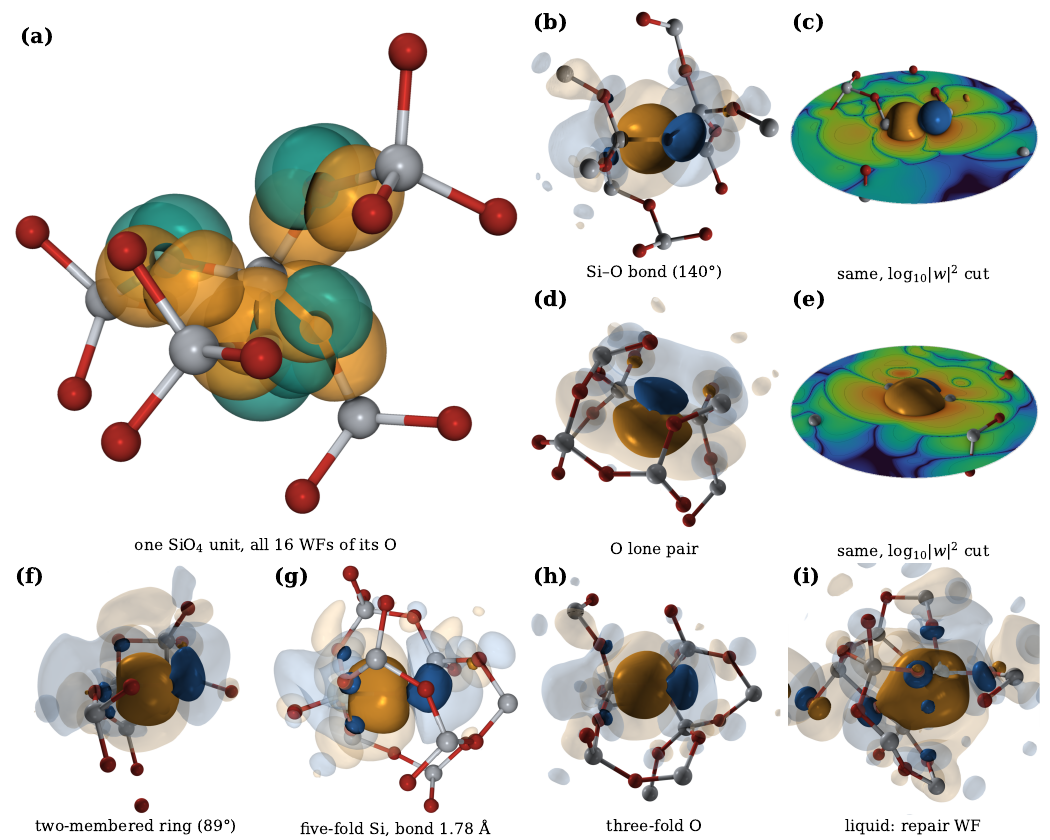}
\caption{The $O(N)$ Wannier functions. (a) One SiO$_4$ unit of the 1536-atom glass with all 16 WFs of its four O at $|w|^2=0.09$~\AA$^{-3}$: Si--O bond WFs amber, lone pairs teal. (b)--(i) Single WFs: solid surfaces at $|w|^2=10^{-2}$~\AA$^{-3}$ (amber $w>0$, blue $w<0$), translucent surfaces at $10^{-4}$~\AA$^{-3}$; Si gray, O red. (b) Si--O bond WF of a bridging O with the median Si--O--Si angle; (c) the same WF standing on its map of $\log_{10}|w|^2$ in the Si--O--Si plane (12 decades, rings at integer decades); (d), (e) a lone pair of the same O, the map in the plane perpendicular to Si--O--Si. (f) Bond WF in a two-membered ring; (g) WF of the longest bond of a five-fold Si; (h) bond WF of a three-fold O; (i) the WF supplied by the non-local repair (see text) in the 4000~K liquid, on the three-fold Si.}
\label{fig:gallery}
\end{figure*}

What do these functions look like?
Figure~\ref{fig:gallery} shows them, in the spirit of the images in Refs.~\cite{B32,B33}.
Every O carries four WFs: two Si--O bond WFs and two lone pairs.
The bond WF is an O-centered hybrid pointing at its Si, with a small back lobe of opposite sign behind the O; the lone pairs point away from both Si.
The translucent surfaces show the tails on the neighboring tetrahedra, and the maps show them over twelve decades.
The defects change these shapes little.
The spreads of the bond WFs of five-fold Si and three-fold O shown in Fig.~\ref{fig:gallery} (0.80--0.83~\AA) lie inside the distribution of all WFs (mean 0.811~\AA, maximum 0.853~\AA).
The most extended of those shown, 0.848~\AA, is the bond WF in the two-membered ring, where two tetrahedra share an edge.
What sets $\Zs$ (Sec.~\ref{sec:decomp}) is invisible at this scale: it lies in the positions of the centers.
The SM shows every case in full: two 3D views and two $\log_{10}|w|^2$ planes for each of 8 WFs of the glass and 78 of the liquid, with cutaways and the decay of all 4096 WFs of the glass.

\begin{figure}[t]
\includegraphics[width=\columnwidth]{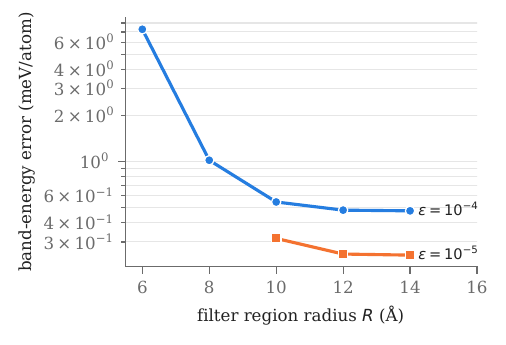}
\caption{Band-energy error of the $O(N)$ WFs against the exact occupied space of the 1536-atom glass, as a function of the filter region radius $R$, for two Newton--Schulz truncation thresholds $\epsilon$.}
\label{fig:conv}
\end{figure}

Figure~\ref{fig:conv} shows convergence in $R$ and $\epsilon$.
The error falls from 7.3~meV/atom at $R=6$~\AA\ to 0.48 at 12~\AA, where the truncation $\epsilon$ sets the floor.
At $\epsilon\leq10^{-5}$ and $R\geq12$~\AA\ the error is 0.25~meV/atom, and it does not change at $\epsilon=10^{-6}$.
The filter width $\delta$ (0.07--0.25~eV) has no effect.
In every run the electronic coordination is 100\% correct.

The 4000~K liquid is a harder test: its gap is 0.07~eV and it contains a one-fold O whose missing occupied state sits on a Si 15.7~\AA\ away.
The conditioning step flags the O, and the repair selects the same Si state as exact SCDM.
That state is the WF in Fig.~\ref{fig:gallery}(i): an $sp^3$-like orbital on a three-fold Si, the dangling bond that holds the charge the one-fold O lacks.
Its spread is 2.30~\AA, against a mean of 0.852~\AA\ and a 99th percentile of 1.02~\AA\ for all WFs of the liquid; all its views are in the SM.
It is the only WF in either system that is not O-centered.
The smallest principal cosine is 0.963 (one of 4096 below 0.99) and the band-energy error 2.1~meV/atom.
The electronic bond count (pairs with $b_\mathrm{OSi}\geq0.15$) is 2045, against 2044 for the exact WFs; 2042 of these coincide with geometric bonds ($<2.3$~\AA; exact: 2041), out of 2054.

The WFs are only approximately orthonormal ($\sim5\times10^{-4}$ after localization).
Does this affect the polarization?
It does not.
The Berry-phase polarization depends only on the occupied subspace and is unchanged for orthonormality errors from $5\times10^{-2}$ to $10^{-5}$.
I tested this on the a-Si WFs of Sec.~\ref{sec:asi}, where the subspace error in the polarization is below 0.007~$\mu$C/cm$^2$.
I compute total polarizations from the determinant formula and use WF centers for their decomposition.

\section{Scaling to 24\,576 atoms}
\label{sec:scale}

\begin{table}[t]
\caption{Wall time (s) of each step on 48 cores of one node (2$\times$ AMD EPYC 9254). Filter cost is given per atom and Chebyshev term. The 6144-atom cell is a $2\times2\times1$ replica of the 1536-atom glass; the 24\,576 column is the run on the kT$=0.3$~eV Hamiltonian (gap 0.63~eV).}
\label{tab:scaling}
\begin{ruledtabular}
\begin{tabular}{lrrr}
$N$ & 1536 & 6144 & 24\,576 \\
\hline
Chebyshev terms $K$ & 880 & 880 & 1566 \\
filter ($\mu$s per atom$\cdot K$) & 17.2 & 17.4 & 14.9 \\
WF nonzeros per column & 598 & 599 & 604 \\
conditioning & 3 & 12 & 52 \\
orthonormalization & 4 & 18 & 90 \\
phase operator & 5 & 20 & 79 \\
Boys (passes) & 41 (4) & 123 (4) & 355 (3) \\
total & 84 & 388 & 1187 \\
\end{tabular}
\end{ruledtabular}
\end{table}

\begin{figure}[t]
\includegraphics[width=\columnwidth]{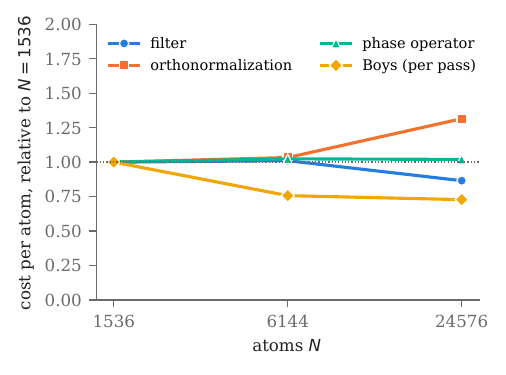}
\caption{Cost per atom of each step, relative to the 1536-atom glass (filter: per atom and Chebyshev term). A constant value means linear scaling.}
\label{fig:scaling}
\end{figure}

Table~\ref{tab:scaling} and Fig.~\ref{fig:scaling} compare three sizes with the same code, settings and hardware.
The 6144-atom cell, a $2\times2\times1$ replica of the 1536-atom glass, is small enough for an exact check.
Its WFs span the exact occupied space with smallest principal cosine 0.998, the band-energy error is 0.547~meV/atom (0.546 for 1536), and the electronic and geometric bond counts agree (8200).
The sum of the four WF centers of each O matches that of its image in the 1536-atom cell to $1.9\times10^{-3}$~\AA\ on average.
For 16 times more atoms, the filter cost per atom and Chebyshev term is constant (17.2, 17.4 and 14.9~$\mu$s), as is the WF sparsity (598--604 nonzeros per column).
Conditioning and the phase operator grow in proportion to $N$.
The orthonormalization is exactly linear from 1536 to 6144 atoms (4.1$\times$ for 4$\times$ the atoms) and grows 5.1$\times$ from 6144 to 24\,576 at unchanged sparsity, which I attribute to memory traffic rather than to the algorithm.
The Boys step grows more slowly than $N$, because the small cells do not keep 48 cores busy with independent boxes.
The whole construction of 65\,536 WFs takes 20~min.
The filter dominates, and its cost is set by the gap through $K\propto1/\delta$.
On the small-gap (0.17~eV) Hamiltonians described in Sec.~\ref{sec:models}, $K$ rises to 5727 and the run takes 44~min.
Summed resident memory peaks below 460~GB (an upper bound, as forked workers share pages).

On the 24\,576-atom glass there is no exact reference, so I check internal convergence and consistency.
\begin{itemize}
\item All 65\,536 WFs are centered on O, four per O; mean spread 0.816~\AA, maximum 0.935~\AA.
\item The electronic bond count equals the geometric one (32\,794) for every atom, including all 36 five-fold and 10 three-fold Si, 30 three-fold and 4 one-fold O.
\item Orthonormality error $\leq7\times10^{-4}$; the Boys functional changes by $<10^{-7}$ in the last two passes; no candidate is flagged.
\item In $R$ (on the kT$=0.1$~eV Hamiltonian): the mean center shift is $2.1\times10^{-3}$~\AA\ from $R=8$ to 10~\AA\ and $0.9\times10^{-3}$~\AA\ from 10 to 12~\AA.
\item Estimated instead of exact $\mu,\delta$ change the centers by $1.4\times10^{-4}$~\AA\ on average.
\item The WFs on the kT$=0.3$~eV Hamiltonian (gap 0.63~eV) and on the recalibrated kT$=0.1$~eV one (gap 0.17~eV) differ by $6\times10^{-3}$~\AA\ in mean center position (99th percentile 0.12~\AA); the electronic coordination is identical.
\end{itemize}
The WFs, and the electronic coordination they define, are insensitive to the remaining uncertainty in the Hamiltonian.

\section{Amorphous silicon}
\label{sec:asi}

The same steps work for a covalent network if the candidates are bond hybrids, one per Si--Si pair within 2.85~\AA, plus one per dangling bond~\cite{B32,B33,SMD00}, and if the localized gap states are taken exactly.
I use the 4096-atom model of Djordjevi\'c, Thorpe and Wooten~\cite{DTW95} on which Stephan, Martin and Drabold computed the decay of $O(N)$ WFs~\cite{SMD00}, relaxed with SiH-ACE-25~\cite{SiHACE25} and treated at the SZ level (Kohn--Sham gap 0.087~eV, 3 three-fold and 27 five-fold atoms).
The filter alone misses the dangling-bond state (principal cosine $10^{-4}$).
Shift-invert gives the 50 states within $\pm0.6$~eV of $\mu$; the 16 occupied ones are used as WFs. With pivoted selection of the bond candidates, the $O(N)$ WFs then span the exact occupied space with smallest principal cosine 0.987, and the Mulliken charges are in error by 0.0012~$e$ rms.
Bond WFs have mean spreads of 1.51~\AA\ (clean) and 1.65~\AA\ (at defects).
Those at regular and moderately distorted atoms fall 3--4~\AA\ per decade, as found by Stephan, Martin and Drabold, who argued that the decay is set by the mobility gap rather than by the Kohn--Sham gap.
The silica WFs support this: they fall one decade per 1.7--1.8~\AA, although the gap of the 1536-atom glass is only 1.0~eV, because that gap belongs to the defect states and extended states are 5.3~eV apart (Sec.~\ref{sec:models}).
The SM gives the a-Si construction in detail, the decay, the spreads and images of the WFs.

\section{Born effective charges}
\label{sec:born}

I computed $\Zs$ by finite differences for 106 atoms of the 1536-atom glass: 32 four-fold Si, 70 two-fold O, both five-fold Si and both three-fold O.
The four-fold Si are six regular sites 8--16~\AA\ from any defect, 20 further sites drawn at random, and the six Si bonded to the three-fold O. Of the two-fold O, six are regular sites and 64 complete the tetrahedra of the selected Si, chosen to cover the range of Si--O--Si angles.
Each atom was displaced by $\pm0.01$~\AA\ along $x$, $y$ and $z$ (636 SCF calculations), and
\begin{equation}
\Zs_{ab}=Z^\mathrm{val}\delta_{ab}-\frac{L}{\pi}\,\frac{\Delta\arg\det\big(C^{\dagger}\hat Z_aC\big)}{2u},
\end{equation}
where $\Delta$ is the difference between the structures displaced by $+u$ and $-u$ along $b$, $C$ spans the occupied space, $\hat Z_a$ is the phase operator of Eq.~(\ref{eq:phase}), $Z^\mathrm{val}$ is the valence charge of the pseudo-ion (4 for Si, 6 for O), and the prefactor $L/\pi=2\times L/2\pi$ contains the factor 2 for the two spin channels.
I write $\Zs_0=\mathrm{tr}\,\Zs/3$ and split each tensor into isotropic ($l=0$), antisymmetric ($l=1$) and symmetric traceless ($l=2$) parts as PC did.

\begin{table*}[t]
\caption{Born charges of regular sites compared with Pasquarello and Car (PC)~\cite{D1}. The $l$ rows give the share of $\|\Zs\|^2$ in each part. ``atom-centered'' uses the phase operator without the dipole and second-moment terms; it was evaluated for the first 16 sites (six regular Si, six regular O, both five-fold Si and both three-fold O), and the table gives the six regular sites of each species, with their full-operator values for comparison. Uncertainties are standard errors of the mean.}
\label{tab:born}
\begin{ruledtabular}
\begin{tabular}{lcccc}
 & PC & all sites (32 Si, 70 O) & six sites, full operator & six sites, atom-centered \\
\hline
$\langle\Zs_0\rangle$ O & $-1.588$ & $-1.556\pm0.014$ & $-1.563$ & $-1.328$ \\
$\langle\Zs_0\rangle$ Si & 3.177 & $3.137\pm0.034$ & 3.057 & 2.527 \\
O, $l=0/1/2$ (\%) & 82.3/0.2/17.6 & 86.8/0.4/12.9 & 84.9/0.4/14.7 & 89.0/1.3/9.7 \\
Si, $l=0/1/2$ (\%) & 96.9/0.5/2.6 & 95.9/1.3/2.9 & 94.5/1.4/4.1 & 88.9/3.6/7.5 \\
\end{tabular}
\end{ruledtabular}
\end{table*}

\begin{figure*}[t]
\includegraphics[width=\textwidth]{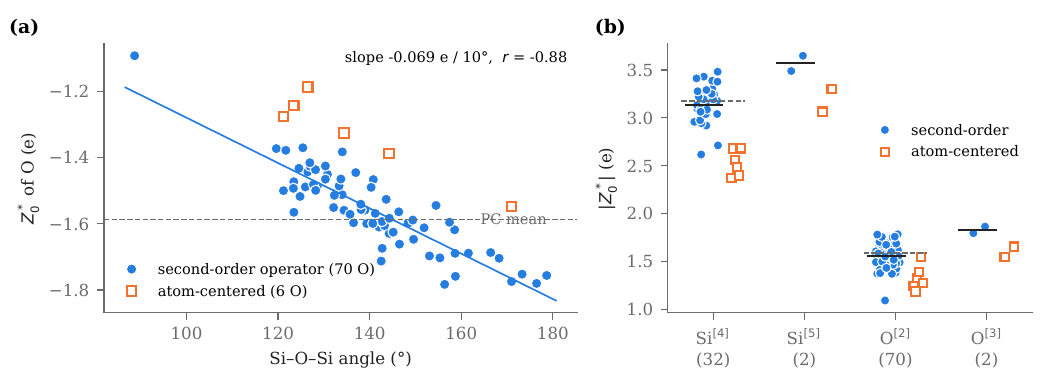}
\caption{(a) $\Zs_0$ of the 70 two-fold O against the Si--O--Si angle with the full phase operator (filled), and of six of them with the atom-centered one (open). The line is a fit to the filled points; the point at 89$^\circ$ is an O of a two-membered ring. Dashed: PC mean. (b) $|\Zs_0|$ of all 106 sites by species and coordination (number of sites in parentheses; bars: means), and the atom-centered values of the first 16 sites (six regular Si, six regular O, both five-fold Si and both three-fold O); dashed: PC means for Si and O.}
\label{fig:born}
\end{figure*}

\paragraph*{Comparison with PC.}
The averages (Table~\ref{tab:born}) are within 2\% (O) and 1.3\% (Si) of PC, smaller than the widths of PC's distributions (0.08 and 0.12); the site-to-site standard deviations here are 0.12 (O) and 0.19 (Si).
For the 25 Si more than 4~\AA\ from a defect the mean is $3.19\pm0.03$, within 0.4\% of PC.
The averages satisfy charge neutrality, $\langle\Zs_\mathrm{Si}\rangle+2\langle\Zs_\mathrm{O}\rangle=0.02\pm0.04~e$ (the sum over the whole cell is tested below).
As in PC, $\Zs$ of O becomes more negative as the Si--O--Si angle opens (Fig.~\ref{fig:born}a): $-0.069~e$ per 10$^\circ$, correlation $-0.88$, over 89--179$^\circ$ ($-0.064~e$ and $-0.86$ without the two-membered ring).
The anisotropy is similar: O has a sizeable $l=2$ part and Si is nearly isotropic (the O anisotropy depends on the basis; Sec.~\ref{sec:disc}).
Six of the 32 four-fold Si have antisymmetric parts larger than PC's, with $\max|Z^{*}_{ab}-Z^{*}_{ba}|=1.0$--1.2 (range over all 32: 0.2--1.2); whether this is physical or a basis effect is open.

\paragraph*{The atom-centered operator.}
If every orbital is placed at its atom's center, i.e.\ only the first term of Eq.~(\ref{eq:phase}) is kept for $I=J$ and the dipoles are dropped, $\Zs$ is 15--17\% too small for both species (Table~\ref{tab:born}, open symbols in Fig.~\ref{fig:born}).
The anisotropy is also distorted: the $l=2$ part of O is too small and the $l=1$ part of Si too large.
The missing piece is the on-site $s$--$p$ dipole, which describes the polarization of an atom's own orbitals as its environment changes.
That a diagonal position operator is incomplete in a tight-binding basis is known~\cite{F6,F7,F10}.
Here I find that for first-principles LCAO $\Zs$ in a silica glass the error is large and systematic.
Tight-binding and semi-empirical schemes often take the position operator diagonal in the atoms; for first-principles local-orbital $\Zs$ the intra-atomic dipoles should be kept.

\paragraph*{Defects.}
The five-fold Si (3.49, 3.65) lie at the top of the four-fold distribution (2.62--3.48) and above PC's range.
The three-fold O ($-1.80$, $-1.86$) are more negative than every two-fold O (down to $-1.78$) and nearly isotropic ($l=0$: 93--95\%).
PC's model contains neither defect.

\paragraph*{Sum rule.}
Rigid translation of the whole cell by $\pm0.01$~\AA\ along $x,y,z$ gives $\sum_I\Zs_I$ directly.
All nine components are below $0.004~e$ for the 1536-atom cell, and the WF-center sum and the Berry phase (modulo its quantum) agree to $10^{-4}$.
This tests translational invariance of the grid and basis; it is not the same test as PC's sum of 72 separately computed tensors (0.07~$e$), which also accumulates per-atom finite-difference errors.

\section{Wannier-center decomposition of $\Zs$}
\label{sec:decomp}

Since $\mathbf P=-2e\sum_n\mathbf r_n$, each $\Zs$ can be written as a sum of WF-center displacements~\cite{D6,A3}.
All WFs of this glass sit on O, so the natural unit is the \emph{O group}, the four WFs of one O.
To keep the identity of each WF under displacement, I parallel-transport the WFs of the undisplaced glass.
For each displaced structure the reference WFs are projected on its occupied space and L\"owdin orthonormalized, with no further localization.
Re-localizing each displaced structure is not an option here.
In a test, 30 Boys sweeps moved $\Zs$ by up to 0.04, because the Boys optimum is flat, while the projected WFs matched the Berry phase to 0.007.
The decomposition depends on this gauge~\cite{D7}; the totals do not.

For all 106 atoms, the WF-center $\Zs$ tensors agree with the Berry phase to 0.020~$e$ in every component.
I split $\Zs_0$ into the ionic charge, the atom's own O group (for O), the O groups bonded to the displaced atom (for Si), O groups in shells 2.3--4~\AA\ and 4--6~\AA, and all O groups beyond 6~\AA.

\begin{figure*}[t]
\includegraphics[width=\textwidth]{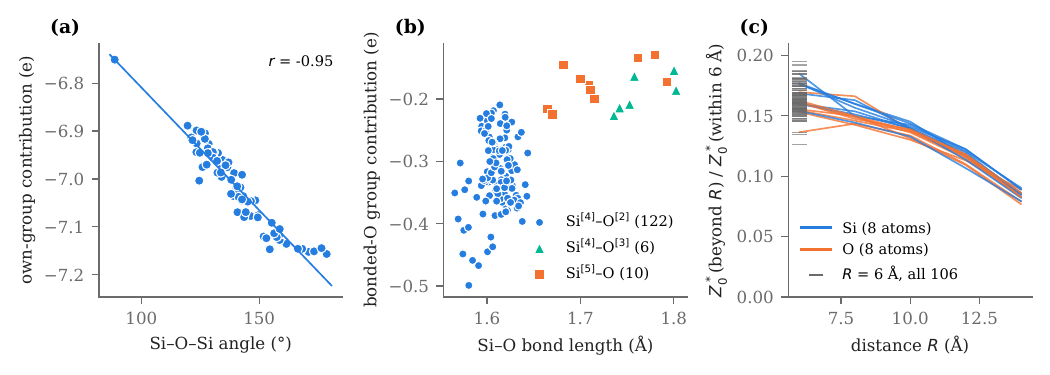}
\caption{Wannier-center decomposition of $\Zs_0$. (a) Contribution of a two-fold O's own WFs against its Si--O--Si angle. (b) Contribution of each bonded O group to $\Zs_0$ of a Si, against the bond length: bonds of four-fold Si to two-fold O (circles) and to three-fold O (triangles), and bonds of five-fold Si (squares). (c) Fraction of $\Zs_0$ carried by O groups farther than $R$ from the displaced atom, relative to the part within 6~\AA, for the first 16 atoms (lines) and, at $R=6$~\AA, for all 106 (ticks). Panels (a) and (b) show all sites.}
\label{fig:decomp}
\end{figure*}

\paragraph*{Oxygen: the angle trend is in the O's own WFs.}
A rigid O ion would contribute $-8$ through its own group.
The actual contribution ranges from $-6.75$ in the two-membered ring (89$^\circ$) and $-6.89$ at 120$^\circ$ to $-7.16$ at 179$^\circ$, correlating with the Si--O--Si angle at $-0.95$ over the 70 two-fold O (Fig.~\ref{fig:decomp}a).
The neighboring O groups (2.3--4~\AA) contribute $-0.31\pm0.05$, with no comparable angle dependence.
So the O electrons lag their nucleus by 0.85--1.25~$e$, and they lag less in a straight bridge.

\paragraph*{Silicon: how far the bonded O's WFs are dragged.}
A Si has no WFs of its own.
Its $\Zs$ is the ionic charge, $+4$, reduced by the response of the WFs of its bonded O.
The sum of the bonded-O contributions accounts for most of the site-to-site variation of $\Zs_0$ of Si (correlation 0.91 over the 34 Si).
A bond from a four-fold Si to a two-fold O (1.57--1.64~\AA, 122 bonds) contributes $-0.21$ to $-0.50$ (mean $-0.32$).
Long bonds contribute much less, whether they belong to a five-fold Si (1.67--1.79~\AA, ten bonds: $-0.13$ to $-0.23$, mean $-0.18$) or join a four-fold Si to a three-fold O (1.74--1.80~\AA, six bonds: $-0.15$ to $-0.23$, mean $-0.19$) (Fig.~\ref{fig:decomp}b).
Within each of these two groups the contribution weakens as the bond lengthens (correlation 0.63 and 0.73).
The electrons of a long bond follow the Si less.
A five-fold Si has five such bonds ($-0.85$ and $-0.90$ in total), so its dynamical charge is at the top of the range: five-fold Si is dynamically more ionic.
A four-fold Si next to a three-fold O has one long bond, but its other three bonds respond more strongly than average (mean $-0.38$), so its charge is not raised.
Among the bonds to two-fold O, whose lengths vary little, the contribution hardly depends on length (correlation 0.16): the four-fold Si with the largest charges (3.48, 3.43) have ordinary bonds whose O groups respond weakly for other reasons.

\paragraph*{Three-fold O.}
The own group ($-7.06$) is like that of a straight bridge; the 2.3--4~\AA\ shell contributes more ($-0.45$, $-0.49$) because a three-fold O has more neighboring tetrahedra.

\paragraph*{A uniform long-range part.}
O groups farther than 6~\AA\ add $0.164\pm0.012$ (standard deviation over the 106 sites) of the local ($<6$~\AA) $\Zs_0$, with the same sign, for every species and defect: $0.174$ for four-fold Si, $0.159$ for two-fold O.
This part decays slowly: for the 16 sites where I resolved it further, about half of it remains beyond 14~\AA\ (Fig.~\ref{fig:decomp}c).
It consists of tiny shifts of thousands of WFs (median $10^{-6}$~\AA\ between $\pm u$), and its total is reproduced by the Berry phase, so it is not noise.
It resembles a dielectric screening response of the medium to the displaced charge, the analogue of the intermolecular charge flow found in liquid water~\cite{D4,D5}.
I have not derived its coefficient, and I have computed it in one cubic cell only. In a periodic cell the split between near and far depends on the size and shape of the cell, so the 14\% is a property of this 1536-atom cell, not a converged bulk value.
Within this cell, a local model of $\Zs$ built from WFs within 6~\AA\ misses about 14\%, nearly as a constant factor.

\section{Discussion}
\label{sec:disc}

\paragraph*{Relation to earlier $O(N)$ WF methods.}
Each ingredient has precedents: polynomial projection of localized trial functions~\cite{B32,B33}, projection of atomic orbitals onto an $O(N)$ density matrix followed by localization~\cite{B34}, pivoted Cholesky and SCDM column selection~\cite{E9,A4}, Newton--Schulz orthonormalization~\cite{B10,B11} and domain-decomposed $\Gamma$-point localization~\cite{B44}.
What is new is the combination.
The candidate set is fixed by chemistry.
A local test detects where it fails, and a non-local repair finds charge-transfer partners anywhere in the cell.
The phase operator is second order and assembled from integral tables.
And the method is validated against exact WFs on a defective glass and a liquid before production on 24\,576 atoms.
For other oxides the same ionic-limit argument applies whenever the occupied space is spanned by the anion valence orbitals; for covalent systems the candidates are bond orbitals (Sec.~\ref{sec:asi}).

\paragraph*{When does shift-invert help?}
In three cases.
First, for localized gap states, such as dangling and floating bonds in a-Si or charged defects.
A candidate set built from chemistry cannot represent them, and shift-invert supplies them exactly; their number is set by the defects, not by $N$.
Second, for small gaps: the filter cost grows as $K\propto1/\delta$, and on the small-gap 24\,576-atom Hamiltonian $K$ rose to 5727 and the time from 20 to 44~min.
If the states near $\mu$ are taken exactly, the filter can stay broad and be corrected inside the window, $w=F_B(H)t+\sum_{i\in\mathrm{win}}[\theta(\mu-e_i)-F_B(e_i)]\,c_ic_i^{T}St$.
Third, for the chemical potential, which inertia counts give without eigenvectors.
The limit is the window itself.
In the 4000~K liquid, whose band tails reach far into the gap, a window that makes the density exact holds 700--800 states, against 79 in the glass; and the fill-in of a sparse factorization of a three-dimensional network grows faster than $N$.
So shift-invert is not $O(N)$.
In practice it is a tiny fraction of the computation: in the 4096-atom a-Si model the 50 window states take 45~s, against 11~min for the whole construction at $R=8$~\AA.
Shift-invert is the tool for the few states that chemistry cannot guess, not for the bulk.

\paragraph*{Limitations.}
The calculations use a single-$\zeta$ basis, but the construction does not depend on it.
The candidates are placed on the first-$\zeta$ $s$ and $p$ orbitals and the projector fills in the second $\zeta$ and the polarization orbitals.
With the exact projector, DZP changes the condition number of the candidates by less than 6\% in 216-atom a-Si, a 300-atom glass and quartz (4.6 to 4.9, 8.6 to 8.7, 4.9 to 5.1), and leaves the Mulliken tails unchanged (SM).
For the 1536-atom glass itself, SZP doubles the gap (1.00 to 1.97~eV), but the electronic bond network is unchanged (2050 bonds in both bases), and the WFs decay about twice as fast (SM).
The phase operator needs integral tables for the new radial functions, computed as for SZ.
What the basis can change is magnitudes: DZP opens the gap of silica by 16--25\%.
Does that change $\Zs$?
For two O and two Si I computed $\Zs$ with the atom-centered operator in SZ and in SZP (gap 1.97~eV).
$\Zs_0$ changes by at most 0.06~$e$ (4.5\%), but the $l=2$ share of the O tensors doubles (0.13 to 0.27 and 0.09 to 0.18).
The isotropic charges do not depend on the basis; the anisotropy of O does.
The Born charges are for 106 sites of one 1536-atom model with only two defects of each kind; the trends for regular sites are well sampled, those for defects are not.
The 24\,576-atom Hamiltonian comes from a KPM self-consistent field whose agreement with exact DFT was established at 1536 atoms only.
I did not compute the infrared spectrum.

\paragraph*{Outlook.}
The decomposition ties $\Zs$ to properties of the static WFs and the geometry: the lag of an O's own WFs, which depends on the bridge angle, and the drag of bonded O groups, which is weaker for long bonds.
Together with the near-constant long-range factor, this suggests local models of $\Zs$ that could be applied to every defect of a large glass, and used for infrared spectra of models far beyond the reach of finite differences.
WF centers from this method could also provide training data for machine-learned dielectric response of glasses~\cite{D14,D18,D19,D21}, where the published SiO$_2$ work treats the crystal.

\section{Conclusions}

I have built Wannier functions without diagonalization and with linear cost.
In amorphous SiO$_2$ they agree with exact WFs in a defective glass and a liquid, and the 65\,536 WFs of a 24\,576-atom glass take 20~min on one node.
In amorphous Si the same steps work with bond candidates and exact gap states from a shift-invert window.
With the full second-order phase operator, $\Gamma$-point Berry-phase Born charges in the local-orbital basis agree with plane-wave results to 2\% over 106 sites, while the common atom-centered operator gives charges 15--17\% too small.
The Wannier-center decomposition explains the angle dependence of the O charge and why five-fold Si sit at the top of the range of Si charges, and it identifies a uniform long-range contribution, about 14\% in the 1536-atom cell.

\begin{acknowledgments}
I acknowledge support from the U.S. National Science Foundation (Grant No.~MRI-2320493). Claude (Anthropic; Claude Opus~5.5, used through Claude Code) was used to write and debug analysis and rendering code, set up and monitor calculations, prepare figures, and draft and edit parts of the text. I reviewed and verified all of this output and take full responsibility for the content of this paper.
\end{acknowledgments}

\section*{Data availability}
The data that support the findings of this article are openly available~\cite{ZENODO}: the structures of the 1536- and 24\,576-atom glasses, the 4000~K liquid snapshot and the relaxed 4096-atom a-Si model; the SIESTA inputs; the Wannier functions (sparse coefficients, centers and spreads) of the 1536-atom glass and the liquid, the centers and spreads of the a-Si and 24\,576-atom WFs, and the coefficients of the a-Si WFs shown in the SM; the Born-charge tensors of the 106 sites and their Wannier-center decomposition; and the code for the construction, the analysis and the figures.

\bibliography{refs}

\end{document}